\documentclass{jpp}
\usepackage{graphicx}

\usepackage[utf8]{inputenc}
\usepackage[T1]{fontenc}
\usepackage{amsmath}
\usepackage{xcolor}%
\usepackage{appendix}
\usepackage{url}

\newcommand{\beq}{\begin{equation}}
\newcommand{\eeq}{\end{equation}}

\newcommand{\vB}{\boldsymbol{B}}
\newcommand{\vx}{\boldsymbol{x}}

\newcommand{\hz}{\hat{\boldsymbol{z}}}

\newcommand{\vu}{\boldsymbol{u}}

\newcommand{\dd}{\mathrm{d}}

\newcommand{\pddt}[1]{\frac{\partial #1}{\partial t}}

\newcommand{\avg}[1]{\overline{#1}}
\newcommand{\vv}{\boldsymbol{v}}
\newcommand{\vr}{\boldsymbol{r}}
\newcommand{\ve}{\boldsymbol{e}}
\newcommand{\hn}{\hat{\boldsymbol{n}}}
\newcommand{\vd}{\boldsymbol{d}}
\newcommand{\vk}{\boldsymbol{k}}
\newcommand{\JJ}{\mathrm{J}}
\newcommand{\WW}{\mathrm{W}}
\newcommand{\PP}{\mathrm{P}}
\newcommand{\TT}{\mathrm{T}}
\newcommand{\vX}{\boldsymbol{X}}
\newcommand{\vY}{\boldsymbol{Y}}
\newcommand{\vep}{\ve^\perp}
\newcommand{\maxgrad}{\mathtt{max\_grad}}
\newcommand{\tailnorm}{\mathtt{tail\_norm}}

\newtheorem{theorem}{Theorem}
\newtheorem{lemma}{Lemma}

\newcounter{question}
\newlength{\qindent}
\newenvironment{question}{%
  \par\medskip\refstepcounter{question}%
  \settowidth{\qindent}{\textbf{Q\thequestion.}\hspace{0.5em}}%
  \noindent\hangindent=\qindent
  \textbf{Q\thequestion.}\hspace{0.5em}\itshape\ignorespaces
}{\par\medskip}
\newcommand{\answerline}{\par\nobreak\noindent
  \hspace*{\qindent}\hangindent=\qindent\upshape\ignorespaces}

\DeclareMathOperator{\sech}{sech}

\newif\ifshowplan\showplantrue

\shorttitle{Smoothness of spherically polarized Alfv\'en waves}
\shortauthor{A. Mallet}

\title{On the smoothness of three-dimensional spherically polarized Alfv\'en waves}

\author{Alfred Mallet\aff{1}
  \corresp{\email{alfred.mallet@berkeley.edu}}}

\affiliation{\aff{1}Space Sciences Laboratory, University of California, Berkeley CA 94720, USA
}

\begin{document}
\maketitle

\begin{abstract}  
Spherically polarized Alfv\'enic structures are ubiquitous in the solar wind and corona, but up to now it has been unclear whether smooth solutions exist in three dimensions. We explain that many previous numerical methods prescribe part of the solution, which often forces the solution to be discontinuous. We find smooth, genuinely three-dimensional, spherically polarized magnetic field states, both in closed form and using a new quadratically convergent Gauss-Newton method. Our solutions have large amplitude, with the angle $\theta$ of the magnetic field to its mean exceeding $90^\circ$ in significant parts of the volume, and a peak $\theta$ of nearly the full $180^\circ$. We also find solutions with sharp gradients that grow linearly with resolution. Such quasi-discontinuous solutions seem to generically appear from arbitrary large-amplitude starting points, and our smooth numerical solutions are only attained by carefully growing them from small to large amplitude and penalizing gradients in the Gauss-Newton method. This has implications for observations of sharp switchback edges in the NASA Parker Solar Probe data, and we suggest several observational tests of our results.
\end{abstract}

\section{Introduction}
One of the most striking discoveries from NASA's Parker Solar Probe was that the magnetic field and solar wind velocity near the Sun are not at all smooth: often, the plasma is full of large-amplitude rotations of the magnetic field accompanied by spikes in the solar wind velocity \citep{bale2019,kasper2019,horbury2020,dudokdewit2020,krasnoselskikh2020,farrell2020,laker2020,mcmanus2020,mozer2020,tenerani2021,bowen2025,ding2026}. These coherent structures often have sharp, nearly-discontinuous boundaries, and reach such large amplitude they can even reverse the radial component of the interplanetary magnetic field, and were hence dubbed \emph{switchbacks}. Their discovery spawned a flurry of proposed theoretical explanations for their presence \citep{squire2020,drake2020,ruffolo2020,schwadron2021} alongside the observational studies. These switchbacks may have important roles in solar wind heating and turbulence \citep{bowen2025,ervin2026}, the scattering of energetic particles \citep{bandyopadhyay2021}, and the measured open flux in the heliosphere \citep{frost2022}. For recent comprehensive reviews of the current state of knowledge on switchbacks, see \citet{badman2026} (properties), \citet{wyper2026} (generation), \citet{mallet2026b} (evolution \& impacts), and \citet{tripathi2026} (connections with solar sources).

Beyond their large amplitudes and sharp boundaries, switchbacks usually share other striking features: (i) the relationship between velocity and magnetic field fluctuations satisfies $\delta\vu = \pm \delta \vB/\sqrt{4\pi\rho}$, (ii) the magnetic field strength is nearly constant $|\vB|=\mathrm{const.}$, and (iii) fluctuations in density $\rho$ and pressure $P$ are relatively weak compared to the large-amplitude rotation $\delta B/B \sim 1$. These are all qualities shared with the nonlinear, large-amplitude Alfv\'en wave: within the MHD model, 
\begin{align}
\pddt{\rho} + \nabla\cdot \left(\rho \vu\right) &= 0,\label{eq:cont}\\
\pddt{\vu}+\vu\cdot \nabla \vu &= -\frac{1}{\rho}\nabla\left(P + \frac{B^2}{8\pi}\right)+\frac{\vB \cdot \nabla\vB}{4\pi\rho} ,\label{eq:mom}\\
\pddt{\vB} + \vu \cdot \nabla\vB &= \vB\cdot \nabla\vu - \vB\nabla\cdot\vu,\label{eq:ind}\\
\nabla \cdot \vB &= 0,\label{eq:divb}
\end{align}
any configuration of magnetic field and velocity satisfying
\beq
\vu = \pm \vB/\sqrt{4\pi\rho},\label{eq:du}
\eeq
and additionally having constant total magnetic-field strength, density, and pressure,
\begin{align}
B^2 = \text{const.},\quad
\rho=\text{const.},\quad
P=\text{const.},
\end{align}
is an \emph{exact nonlinear solution} \citep{goldstein1974}, as can be seen by substitution into Eqs.~(\ref{eq:cont}--\ref{eq:divb}). Importantly, this is apparently true \emph{regardless of three-dimensional structure}. Transforming to the mean rest frame of the plasma (the frame with average velocity $\avg{\vu}=0$), the configuration propagates with group velocity equal to
\beq
\boldsymbol{v}_g=\mp\boldsymbol{v}_{\rm A}=\mp\avg{\vB}/\sqrt{4\pi\rho},\label{eq:vA}
\eeq
the Alfv\'en velocity, regardless of its amplitude; i.e. without steepening. In the frame moving with the wave, these nonlinear solutions have an intuitive physical interpretation: magnetic tension provides exactly the centripetal acceleration of the Alfv\'enic flow directed along the curved field lines.

This solution is rather general, also being valid in  collisionless plasmas at scales much larger than the ion gyroradius $\nabla \ll 1/\rho_i$ \citep{barnes1971}, and, with minor modifications, in relativistic MHD \citep{mallet2021b}. Because $|\vB|$ is constant, the vector $\vB$ moves on a sphere: these three-dimensional Alfv\'en waves are \emph{spherically polarized}, and the fluctuation $\delta\vB$ from the mean magnetic field $\avg{\vB}$ has $\delta B\leq 2B$ \citep{matteini2018}, where $\delta B = |\delta \vB|$ and $B=|\vB|$.

However, finding actual spherically polarized solutions in three dimensions turns out to be rather challenging, due to the joint constraints of $\nabla\cdot \vB=0$ and $B^2=\text{const}$. To our knowledge, no closed-form fully-three-dimensional spherically polarized solution was known at \emph{any} amplitude $\delta B/B$ before the current paper, with many numerically-generated solutions \citep{roberts2012,valentini2019,huang2026,tenerani2026} additionally exhibiting sharp discontinuities (suggestive, again, of the sharp boundaries in the PSP data). Our current mathematical understanding of spherical polarization is thus somewhat limited.

Due to the fixed Alfv\'enic relationship between $\vu$ and $\vB$ and the constancy of the other MHD variables, the problem reduces to studying configurations of a divergence-free unit vector field $\vB$. The subject of this paper specifically amounts to attempting to answer two (deliberately vaguely stated) linked questions, using analytic theory and a new, quadratically convergent numerical algorithm for generating spherically polarized states (Sec.~\ref{sec:alg}).
\begin{question}\label{q:smooth}
    Do smooth, truly three-dimensional spherically polarized configurations of $\vB$ exist at any amplitude $\delta B/B\leq2$?
    \answerline{We are able to fully answer this: \textbf{yes, they do exist}, contrary to previous suggestions in the literature \citep{tenerani2026,valentini2019}. In Sec.~\ref{sec:3d_helix_family} we present what are, to our knowledge, the first closed-form examples of fully three-dimensional spherically polarized states: a specific helical solution family with one free seed function, reaching arbitrarily large amplitude. We also provide numerically-generated large-amplitude smooth examples using our new numerical algorithm, in Sec.~\ref{sec:grow}.\footnote{In Appendix~\ref{app:octant}, we also show another, more elementary example family of fully three-dimensional smooth solutions, that are limited in amplitude.}}
\end{question}
\begin{question}\label{q:disc}
    In what situations and why do discontinuities form in spherically polarized states?
    \answerline{We argue in Sec.~\ref{sec:bg} that many of the discontinuities appearing in numerically constructed spherically polarized states in the literature \citep{roberts2012,valentini2019,tenerani2026} arise from prescribing part of the data, and that other methods that allow all components of the magnetic field to coadjust everywhere in the domain (e.g. \citet{squire2022} and our Sec.~\ref{sec:alg}) can avoid these singularities. We also show in Appendix~\ref{app:twist} that if the field-aligned current (equivalently, the twisting of field lines) vanishes everywhere, the only smooth constant-$|\vB|$ state is the trivial uniform magnetic field, and provide a family of non-uniform but singular spherically polarized solutions with no field-aligned current. In Sec.~\ref{sec:disc}, we show that our numerical method can also produce apparently discontinuous solutions if the initial condition starts far from a spherically polarized state, but it is not clear if these are true discontinuities, or simply unconverged at accessible numerical resolution. In this paper, we were only able to produce smooth, large-amplitude solutions by carefully growing the state from small amplitude, selecting steps that penalize gradients (Sec.~\ref{sec:grow}).
    }
\end{question}

Overall, we find that smooth solutions exist at all amplitudes, but that it may be easier for the system to ``find'' the smooth ones at smaller amplitude. This may provide a physical explanation of the presence of discontinuous switchback boundaries in the spacecraft data: the physical process producing the switchbacks (likely solar wind expansion, see \citet{squire2020}) need not carefully step along the smooth manifold, and therefore is increasingly likely to produce ever sharper gradients as the normalized amplitude increases. Our numerical algorithm may also provide a useful tool for generating input data for 3D MHD simulations, as well as synthetic spacecraft data.

\section{Background and previous work}\label{sec:bg}
In this section we will review work on the specific mathematical questions Q\ref{q:smooth}--Q\ref{q:disc}. We begin by addressing these in one dimension, and then show that many existing methods for three-dimensional fields may be limited: they do not allow the magnetic field to completely explore the space of possible solutions.

\subsection{Barnes \& Hollweg amplitude limit}\label{sec:barnes}
In the same year as the first theoretical model of the three-dimensional spherically polarized state \citep{goldstein1974}, it was noticed by \citet{barnes1974} that $B^2=\text{const.}$ imposes strict geometric constraints on the allowable waveforms, even in one dimension. For example, let us suppose that all the variation in the system is along the $\hat{\vx}$ direction, so that $B_x$ is a constant by $\nabla\cdot\vB=0$. We additionally fix $B_y = A\sin x$, the total field strength $B^2=1$, and take the mean field $B_0$ pointing in the $x-z$ plane at an angle $\theta$ to the $x$-axis. Then, $B_x=B_0\cos\theta$, and
\begin{equation}
    B_z = \pm \sqrt{1-B_0^2\cos^2\theta-A^2\sin^2x}.
\end{equation}
From this we can already see that $A^2 \leq C^2=1-B_0^2\cos^2\theta$: the amplitude of the sinusoidal $B_y$ cannot go above a $\theta$-dependent value, with the maximum $A=C=1$ at $\theta=\pi/2$ (mean field perpendicular to $\hat\vx$). At this threshold, $B_z=C|\cos x|$, a function with sharp corners at the zeros of the cosine. For $A<C$ the square root never vanishes, so to have continuous solutions for $\theta>0$ we must take only one branch; we assume $+$.\footnote{If $A=C$, one might think we could switch branches: but this is inconsistent with the average $B_z$ being greater than zero, as it is required to be for all $\theta>0$. If $\theta=0$, we have a famous special case: the average $B_{0z}=B_0\sin\theta=0$ and we can switch branches at every zero, allowing an arbitrary-$A/B_0$, circularly polarized parallel-propagating Alfv\'en wave.} The $\vB$ vector traces out a circular arc, so this special, one-dimensional case of spherical polarization is termed \emph{arc polarization}. $B_z$ averaged over the wave period must equal $B_{0z}=B_0\sin\theta$, but also,
\begin{equation}
    \avg{B}_z = \frac{2C}{\pi}E\left(\frac{A^2}{C^2}\right),
\end{equation}
where $E(m)$ is the complete elliptic integral of the second kind, with $E(0)=\pi/2$ and $E(1)=1$ (the minimum value, attained when $A=C$). From this, we can obtain that the maximum allowable amplitude $A$ occurs when $A=C$, and $\avg{B}_z = B_0\sin\theta= 2CE(1)/\pi = 2A/\pi$, which we write as
\begin{equation}
    \frac{A}{B_0} = \frac{\pi}{2}\sin\theta,\label{eq:thresh}
\end{equation}
a strict amplitude threshold for one-dimensional waves \textbf{with $B_y$ held sinusoidal}. If we were to relax the requirement that the field is continuous, we could achieve arbitrarily large amplitude $A/B_0$.

However, the threshold (\ref{eq:thresh}) is artificial, and results from the prescription of sinusoidal $B_y$. For example, modifying the above example, there is a solution
\begin{equation}
    B_y = C\tanh(\lambda\sin x), \quad B_z = C\sech(\lambda \sin x), \quad B_x = \sqrt{1-C^2},
\end{equation}
which has $B^2=1$ exactly, valid for any $C\leq1$. The peak amplitude of $B_y$ is $A=C\tanh\lambda$. Normalized by $B_0$, we have
\beq
\frac{A}{B_0} = \frac{A}{\sqrt{1-C^2+\avg{B}_z^2}}.
\eeq
We can bound the mean field in the $z$ direction: using $\sech(z) \leq 2e^{-z}$, $\sin x \geq 2 x/\pi$ for $0\leq x\leq\pi/2$, and symmetry to reduce the integration to a quarter period,
\begin{equation}
    \avg{B}_z = C\avg{\sech(\lambda \sin x)} \leq \frac{2C}{\pi}\int_0^{\pi/2}2 e^{-2\lambda x/\pi}\dd x\leq\frac{2C}{\lambda},
\end{equation}
a strict upper bound, so we can achieve \emph{any} $A/B_0$ by setting $C=1$ (perpendicular propagation) and $\lambda$ sufficiently large: steepening of gradients, but \textbf{not a discontinuity.}

The conclusion is that at least some discontinuities are removable, \textbf{by co-adjusting all components of the magnetic field together}. Finally, we would be remiss not to mention that there is another amplitude limit of a more fundamental nature: since the magnetic field wanders on a sphere, the maximum difference $\Delta \vB$ between any two points satisfies $|\Delta \vB|\leq 2B$ \citep{matteini2018}. In fact, we can approach this limit in \emph{both} examples above: one should interpret the \citet{barnes1974} amplitude limit as, rather, a limit on how small the \emph{mean field} can get relative to the fluctuations when one component is held sinusoidal, while keeping the field smooth.

\subsection{Previous numerical methods for generating spherically polarized fields}
While one-dimensional (see Sec.~\ref{sec:barnes} above), two-dimensional \citep{landi2005,tenerani2020}, and recently 2.5-dimensional \citep{shi2024} smooth, exact spherically polarized solutions exist in closed form, to our knowledge no fully three-dimensional, exact, smooth, closed-form example was known before the present work (Sec.~\ref{sec:3d_helix_family}). Instead, several groups have used a variety of numerical techniques to investigate the structure of the three-dimensional states. Right from the start, \citet{goldstein1974} outlined the fact that the constraints $\nabla\cdot \vB=0$ and $B^2=1$ could be rewritten in terms of a system of first-order differential equations for angle $\theta$ and $\phi$ on a sphere, potentially soluble using the method of characteristics. However, they stopped short of actually solving the equations\footnote{It took until the recent work of \citet{tenerani2026} for someone to pick up this technique.}: apart from the statistical observations of \citet{barnes1981} (and notwithstanding work on the steepening of one-dimensional parallel-propagating fluctuations started by \citet{cohen1974} and the subsequent extensive literature on Alfv\'en solitons \citep{kakutani1969,mjolhus1986,mallet2023b}), the full three-dimensional problem was abandoned for many years. In \citet{vasquez1996a,vasquez1998a,vasquez1998b}, the authors generated one- and two-dimensional rotational discontinuities using hybrid simulations: a potential dynamical scheme for regularizing the boundaries. The three-dimensional schemes that subsequently emerged can be placed into two classes: prescription, and co-adjusting.

\textbf{Prescription schemes.---} To our knowledge, \citet{roberts2012} was the first work outlining a numerical method designed to construct approximately spherically polarized magnetic fields. They iteratively optimize the phases of each Fourier mode \emph{while keeping the amplitude of each fixed}\footnote{While their method should work in three dimensions, it was only actually demonstrated for a one-dimensional spectrum.}. They found that their optimized field generically contained sharp jumps. \citet{valentini2019} used a different scheme, achieving much better convergence: \emph{keeping two components of the magnetic vector potential $A_x,A_y$ fixed}, and solving the constraints to determine the last, $A_z$: again finding that their solutions necessarily involved sharp jumps. \citet{tenerani2026} picked up the characteristics method proposed by \citet{goldstein1974} for the angles $\theta$ and $\phi$, prescribing the former throughout the domain, and solved for three-dimensional spherically polarized states within one half of the full sphere. Their three examples all involve fixing $\phi(x,y,0)$ and integrating the characteristics in $z$; they find that, generically, the characteristics cross at some $z$, forming caustics. 

All three of these schemes follow the same philosophy: the system of constraints is under-specified, and to find the solution one can fix part of the data and solve. All three generically show the formation of discontinuous solutions. However, this approach suffers from the same issue as the one-dimensional \citet{barnes1974} example (Sec.~\ref{sec:barnes}): by adjusting \emph{all} the data together, one can potentially avoid the problematic discontinuities.

\textbf{Co-adjusting schemes.---} \citet{squire2022} used a rather different scheme: inspired by a one-dimensional model of expanding large-amplitude Alfv\'en waves \citep{mallet2021} as well as the numerical observations of approximately spherically polarized states in expanding-box MHD simulations \citep{squire2020}, they developed a model in which an exponential growth term is added to the MHD induction equation, and the velocity field is chosen to precisely maintain the constancy of $B^2$. Evolving in time, spherically polarized solutions are obtained. In one dimension, gradients converge as resolution is increased, in a similar way to the $\tanh$-modified example in Sec.~\ref{sec:barnes}. In two dimensions, some solutions have maximum gradients diverging $\propto N^{0.8}$ as the resolution $N$ is increased, while other solutions were manifestly smooth and converged by $128^2$ at a large amplitude of $A=\delta B/\avg{B}=5$: whether the diverging cases are true discontinuities, rather than sharp, unresolved gradients, is unknown. They suggested, given that the technique can produce smooth solutions in 2D, there does not seem to be an obstruction to making 3D smooth solutions: indeed, the small-amplitude initial condition to their (modest-resolution) 3D run could be considered the first smooth, fully three-dimensional spherically polarized state obtained numerically, with their optimization method for the initial condition being a direct precursor to our method (Sec.~\ref{sec:alg}). Finally, recent work by \citet{huang2026} used an iterative scheme: taking an initial field, and repeatedly projecting onto $\nabla\cdot\vB=0$ and pointwise renormalization $\vB\to\vB/B$, achieving at best linear convergence close to the spherically polarized state, but without any convergence proof provided. Their technique also produces sharp gradients, but at a single resolution of $128^3$ for one initial condition it is unclear if the gradient is a true discontinuity or is simply unresolved.

What should we take from all this previous work? Here, we suggest that prescription can introduce artificial amplitude limits on smooth solutions; going beyond these limits requires discontinuities. We will make this more explicit in Sec.~\ref{sec:presc} below, before showing how to correct this with careful choice of the prescription in Sec.~\ref{sec:3d_helix_family}. We use the alternative approach, co-adjusting the whole spherically polarized state numerically, in Secs.~\ref{sec:alg}--\ref{sec:grow}, providing numerical examples of three-dimensional spherically polarized fields.

\subsection{Prescription often forces discontinuities}\label{sec:presc}
First, we note parenthetically for the record that any ``jump'' in $\vB$ that is part of a spherically polarized solution ($|\vB|=1$ everywhere) must be a rotational discontinuity tangential to the interface: this is intuitively obvious, since only rotations of $\vB$ are allowed in our case. Before beginning our analysis, it will be useful to say what ``prescription'' means a bit more precisely: here, we define it as setting a single component of $\vB$ to some known function $f$, say $B_z=f(x,y,z)$ (without loss of generality), with $|f|<1$.\footnote{This is essentially the same prescription scheme as \citet{tenerani2026}. While it is slightly different from the prescriptions in \citet{roberts2012} and \citet{valentini2019}, we suggest that the same mechanism applies, no matter how one prescribes part of the data.} Then,
\begin{equation}
    \vB_\perp = \rho (\cos\phi,\sin\phi), \quad \rho = \sqrt{1-f^2}.
\end{equation}
The remaining unknown $\phi$ must satisfy
\begin{equation}
    \partial_x(\rho\cos\phi) + \partial_y(\rho\sin\phi)=-\partial_z f,
\end{equation}
which encodes $\nabla\cdot\vB=0$. Writing $\ve(\phi)=(\cos\phi,\sin\phi)$ and $\vep(\phi)=(-\sin\phi,\cos\phi)=\hz\times\ve(\phi)$, we find
\begin{equation}
    \vep(\phi)\cdot \nabla_\perp \phi = g(x,y,z,\phi), \quad g=-\left[\ve(\phi)\cdot\nabla_\perp\rho +\partial_zf\right]/\rho.\label{eq:chareq}
\end{equation}
Thus $\vep(\phi)$ defines the direction of the characteristics of $\phi$, depending itself on $\phi$: the equation is fundamentally nonlinear.

\subsubsection{Constant prescribed component}
The situation is especially simple if we require $f$ to be constant: in that case, we recover a result originally due to \citet{barnes1976}:
\begin{theorem}\label{thm:constcomp}
Let $\vB$ be a $C^1$ unit divergence-free field on $\mathbb T^3$ with one Cartesian component constant, $B_z\equiv f_0$, $|f_0|<1$. Then $\vB$ depends on $z$ alone,
\begin{equation}
\vB=\left(\rho\cos\phi(z),\ \rho\sin\phi(z),\ f_0\right),
\end{equation}
which is the parallel-propagating circularly polarized wave with arbitrary profile $\phi(z)$.
\end{theorem}
\begin{proof}
    Eq.~(\ref{eq:chareq}) becomes
    \begin{equation}
        \vep(\phi)\cdot \nabla_\perp \phi =0,
    \end{equation}
    and $\phi$ is constant along characteristics: thus, so is $\vep(\phi)$. If $\phi$ took two values $\phi_1$, $\phi_2$ along different characteristics with $\vep(\phi_1)\neq\pm\vep(\phi_2)$, then the characteristics would cross, a contradiction. Thus, all the characteristics must be parallel, and $\phi$ is one of two antipodal directions. Continuity of $\vB_\perp$ at each $z$ means that, further, $\phi$ is constant on each $z$-slice, and arbitrary from slice to slice.
\end{proof}
In other words, no continuous state with a constant component has any transverse structure at all: it is one-dimensional. The non-constant $\vB_\perp$ moves on a circle of radius $\rho$ in an arbitrary fashion as $z$ is varied: a generalization of the classic circularly-polarized Alfv\'en wave. Our statement of Theorem \ref{thm:constcomp} is in fact slightly more general than \citet{barnes1976}, who only considered the case where $f=0$, i.e. planar field.

\subsubsection{Varying prescribed component}
We now study the more general case, where Eq.~(\ref{eq:chareq}) applies. The equations for the characteristics are
\begin{equation}
    \dot{\vX} = \vep(\phi), \quad \dot{\phi}=g,
\end{equation}
with $\mathrm{d}/\mathrm{d}\tau$ denoted as a dot, $\tau$ being the arc length along the characteristic and $\vX$ its position in the $x$--$y$ plane. We march the characteristics from some initial data $\Gamma$ given by $\vX_0(\xi),\phi_0(\xi)$, where $\xi$ is a label. The linearization in the label is
\begin{equation}
    \dot{\vY} = -\ve(\phi)\psi, \quad \dot{\psi} = \vY\cdot\nabla_\perp g + g_\phi \psi,\label{eq:Ydot}
\end{equation}
where $\vY = \partial\vX/\partial\xi$, $\psi = \partial\phi/\partial \xi$, and $g_\phi=-(\vep\cdot\nabla_\perp\rho)/\rho$. The solution only remains single-valued if the map $(\tau,\xi)\to\vX$ remains invertible, i.e. if the Jacobian determinant $J\neq0$, with
\begin{equation}
    J = \mathrm{det}\left[\frac{\partial\vX}{\partial \tau},\frac{\partial\vX}{\partial\xi}\right] = \mathrm{det}\left[\vep(\phi),\vY\right].
\end{equation}
Using $\mathrm{det}[\vep,\ve]=-1$ and Eq.~(\ref{eq:Ydot}), we obtain
\begin{equation}
    \dot{J} = \psi - g K, \quad \dot{K} = g J,
\end{equation}
with $K=\mathrm{det}[\ve,\vY]$. The behaviour of the component of the gradient along $\ve$ is fundamentally connected to $J$. Writing $\nabla_\perp\phi$ in the basis $\ve,\vep$ and dotting with $\vY$ to form $\psi$, we find
\begin{equation}
    \ve\cdot\nabla_\perp\phi = \frac{g K-\psi}{J} = -\frac{\dot{J}}{J},
\end{equation}
so the gradient blows up when $J=0$ unless $\psi=gK$.

Without careful choice of the initial data and $f$, it is easy to see that $J$ will often reach zero: this is what \citet{tenerani2026} found in their examples. However, it does not mean that any $f$ necessarily must cause the gradient to blow up. In the next section, we carefully design a solution that avoids this problem: $J>0$ everywhere, so the solution remains smooth throughout all of space.

\section{A closed-form family of smooth 3D solutions at any amplitude}\label{sec:3d_helix_family}

Consider the unit magnetic field
\begin{equation}
    \vB = (\sin\theta\cos kz, \sin\theta\sin kz, \cos\theta),
\end{equation}
where $\theta$ is defined implicitly by
\begin{equation}
    \cot\theta = C\left(x+\frac{\cot\theta}{k}\sin kz, y+\frac{\cot\theta}{k}(1-\cos kz)\right),\label{eq:cotdef}
\end{equation}
where $C$ is an arbitrary smooth function of two variables; we assume $k>0$ without loss of generality. The field is genuinely three-dimensional unless $C$ depends on a single linear combination of $x$ and $y$. Now, 
\begin{align}
    \nabla\cdot \vB &= \cos\theta \left[(\partial_x\theta)\cos kz + (\partial_y\theta)\sin kz\right]-\sin\theta \partial_z\theta,\\
    &= \boldsymbol{V}\cdot \nabla \theta,
\end{align}
where $\boldsymbol{V} = \partial_\theta \vB$. So, $\vB$ is divergence-free if and only if $\theta$ is constant along curves everywhere tangent to $\boldsymbol{V}$. These characteristics are defined by
\begin{equation}
    \theta=\theta_0, \quad \frac{\dd x}{\dd z}= -\cot\theta_0\cos kz, \quad \frac{\dd y}{\dd z} = - \cot\theta_0\sin kz,
\end{equation}
whose solutions are helices,
\begin{align}
    x &= x_0 - \frac{\cot\theta_0}{k}\sin kz, \label{eq:xdef}\\
    y &= y_0 - \frac{\cot\theta_0}{k}(1-\cos kz). \label{eq:ydef}
\end{align}
Prescribing $\theta$ on $z=0$ gives a solution. Writing $\cot\theta_0=C(x_0,y_0)$, we obtain Eq.~(\ref{eq:cotdef}). Encoding (\ref{eq:xdef}--\ref{eq:ydef}) as the map $(x,y) = p(x_0,y_0)$, the Jacobian determinant is
\begin{equation}
    J = \mathrm{det}\nabla_{\perp0}p = 1-\frac{1}{k}\left[(\partial_{x_0}C)\sin kz + (\partial_{y_0}C)(1-\cos kz)\right].
\end{equation}
Consider the function
\begin{equation}
    g=a \sin kz + b(1-\cos kz).
\end{equation}
Writing $a=R\cos\alpha$, $b=-R\sin\alpha$, where $R=\sqrt{a^2+b^2}$, we may write
\begin{equation}
    g= b + R\sin(kz+\alpha),
\end{equation}
whose maximum is $b+\sqrt{a^2+b^2}$. Applying this to the Jacobian, if 
\begin{equation}
\sup(\partial_{y_0}C+|\nabla_{\perp0} C|)< k,\label{eq:supbound}
\end{equation}
then $J>0$ everywhere.

Now consider the function
\begin{equation}
    F(c) = c - C\left(x+\frac{c}{k}\sin kz, y+\frac{c}{k}(1-\cos kz)\right),
\end{equation}
whose zeros are the solutions of Eq.~(\ref{eq:cotdef}) at $x,y,z$. Taking the derivative with respect to $c$, 
\begin{equation}
    F'(c) = 1 - \frac{1}{k}\left[(\partial_{x_0}C)\sin kz + (\partial_{y_0}C)(1-\cos kz)\right],
\end{equation}
which for any trial $c$ is $J$ evaluated at the point $(x+\frac{c}{k}\sin kz,\ y+\frac{c}{k}(1-\cos kz))$. Thus, $F'(c)\ge\delta \equiv 1-\sup(\partial_{y_0}C+|\nabla_{\perp0}C|)/k>0$, and $F$ is strictly increasing; since $F(c)\geq F(0)+\delta c$ for $c>0$ and $F(c) \leq F(0)+\delta c$ for $c<0$, $F$ has exactly one zero, so the map is bijective: each point $(x,y,z)$ lies on one and only one helix. Moreover, differentiating $F=0$ gives $\nabla c = -\nabla F/F'$, which is finite since $F'>0$, so $\cot\theta$ and $\theta$ are smooth. In other words, we have constructed a smooth, three-dimensional spherically-polarized magnetic field.

What amplitude is attainable for this family of solutions? On each $z$-plane, $\theta$ takes values given by $\mathrm{arccot} C$, with $z$ fixing the azimuthal angle. In total, providing that the domain spans a full period in $z$, the fraction of the unit sphere covered by the solution is
\begin{equation}
    f_{covered} = \frac{1}{2}\left[\frac{C_{max}}{\sqrt{1+C_{max}^2}}-\frac{C_{min}}{\sqrt{1+C_{min}^2}}\right].
\end{equation}
On an unbounded domain the whole sphere, except the two poles, can be covered by judicious choice of $C$. In this sense, we can attain any amplitude from our family of solutions. In a triply periodic box, $C$ is bounded: finite polar caps are always missing, with half-angle $\approx\mathrm{arccot}(\max|C|)\propto 1/k$ and gradients $\propto k$. 

Finally, what happens if Eq.~(\ref{eq:supbound}) is not satisfied? Then, $J$ reaches zero, and the prescription fails, with the same mechanism as we outlined already in Sec.~\ref{sec:presc}. This is a serious limitation of this example: note that Eq.~(\ref{eq:supbound}) loosely speaking means that $k_\perp$ cannot be too large compared to $k_\parallel$, the opposite of what is seen in real switchbacks observed in the solar wind \citep{laker2020}. Moreover, the specific form of this family of solutions is highly idealized and constrained, which motivates our numerical approach later in the paper (Sec.~\ref{sec:alg}). However, this family establishes mathematically that smooth, three-dimensional, spherically polarized solutions are in fact possible.

\subsection{Examples}
The family we have found is quite general; here we provide three simple examples.

\paragraph{\textbf{One-dimensional circularly-polarized wave.---}} Setting $C$ to be a constant recovers the classic parallel-propagating, circularly-polarized wave. The whole family is in some sense a generalization of this simple, well-known case.

\paragraph{\textbf{Two-dimensional reversal.---}} Choosing $C(x_0,y_0)=ax_0+by_0$ with $b+\sqrt{a^2+b^2}<k$, Eq.~(\ref{eq:cotdef}) is linear in $\cot\theta$, and
\begin{equation}
    \cot\theta = \frac{ax+by}{1-(a/k)\sin kz +(b/k)(\cos kz -1)}.
\end{equation}
The denominator is positive because $b+\sqrt{a^2+b^2}<k$. As $ax+by\to\pm\infty$, $\vB\to \pm \hz$ with 
\begin{equation}
    |\vB_\perp| =\sin\theta \approx 1/\cot\theta,
\end{equation}
scaling as $1/l$, where $l=|ax+by|/\sqrt{a^2+b^2}$ is the distance from the reversal line at $ax+by=0$. This example's magnetic field covers the whole unit sphere, except the poles.

\begin{figure}
    \centering
    \includegraphics[width=\textwidth]{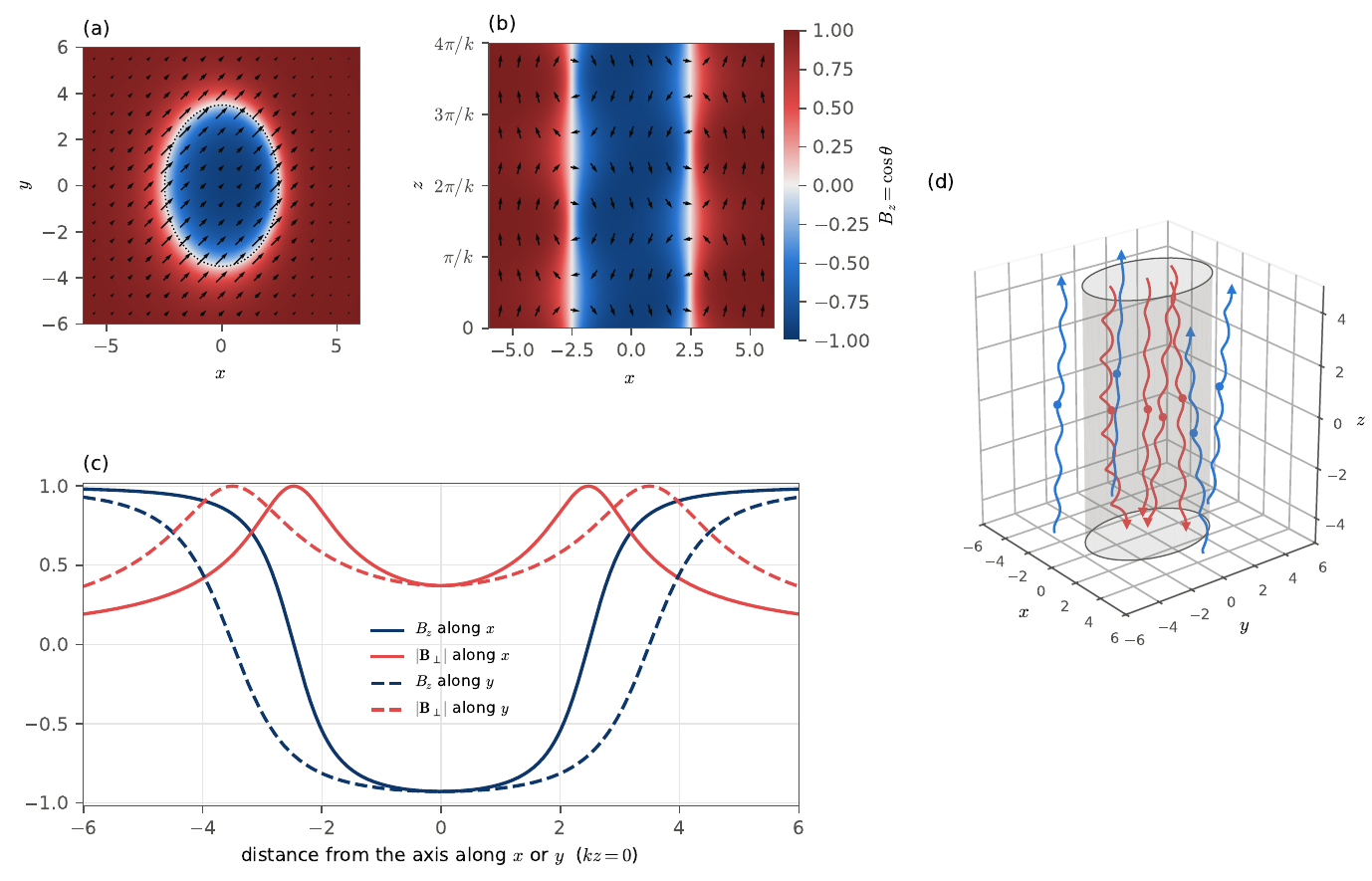}
    \caption{Elliptical tube reversal, $C=a\sqrt{1+x_0^2+y_0^2/2}-c_0$ with $a=1.5$, $c_0=4$, $k=4$. (a) $B_z$ (colour) and $\vB_\perp$ (arrows) at $kz=\pi/4$; the dotted ellipse marks $B_z=0$. (b) $B_z$ (colour) and $(B_x,B_z)$ (arrows) in the plane $y=0$. (c) $B_z$ and $|\vB_\perp|$ along the $x$ and $y$ axes at $kz=0$. (d) A few magnetic field lines passing through $z=0$ inside (red) and outside (blue) the surface $B_z=0$ (grey).}
    \label{fig:tube}
\end{figure}

\paragraph{\textbf{Three-dimensional elliptical tube reversal.---}} Choose 
\begin{equation}
C(x_0,y_0)=a\sqrt{1+x_0^2+y_0^2/2}-c_0,
\end{equation}
with $0< a < k/\sqrt{2}$. The field is smooth everywhere. With $r$ the distance from the $z$-axis, $\vB\to \hz$ as $r\to\infty$ with (again) $B_\perp \propto 1/r$, the constant of proportionality depending on the direction in the $x$--$y$ plane. Suppose we choose $a<c_0$: then $B_z$ reverses direction within a tube. On an elliptical cylinder enclosing the $z$ axis, $B_z=0$, while at $r=0$ and $kz=0$, $B_z=(a-c_0)/\sqrt{1+(a-c_0)^2}$. An example with $a=1.5$, $c_0=4$, $k=4$ is illustrated in Fig.~\ref{fig:tube}.


\section{An efficient numerical procedure to generate arbitrary-amplitude Alfv\'enic states}\label{sec:alg}
As mentioned earlier, the example family of the previous section is rather unrealistic, and very different to the observed switchbacks. Here, we instead outline a numerical procedure for generating spherically polarized states of arbitrary amplitude. We work in a triply periodic box with length $2\pi$ in $x,y,z$, so wavenumbers are integers. We will use $2/3$ dealiasing: we work with data limited to 
\begin{equation}
    S = \{ \vk \in \mathbb{Z}^3: |k_i|< N/3 \text{ for } i=1,2,3 \},\label{eq:dealias}
\end{equation}
with $\TT$ the band projection operator. 
We define the constraint
\begin{equation}
    G(\vB) = (\nabla\cdot\vB,\TT q), \quad q=\frac{1}{2}(B^2-1),\label{eq:constraint}
\end{equation}
then, a spherically polarized state satisfies $G(\vB)=0$. The system, as mentioned previously, is underdetermined: we have two scalar equations for the three components of $\vB$, so there is a whole family of solutions, and we must choose which one. The prescription methods mentioned in Sec.~\ref{sec:bg} do this by prescribing part of the data. Here, we will instead use a weighted minimum norm of the correction. It is worth mentioning here that both of these methods are \emph{modelling decisions}, and neither corresponds to how the states are formed in nature.\footnote{A more physically motivated approach was taken by \citet{squire2022}, who solved an induction equation with an added exponential growth term, similar to the expanding box model \citep{grappin1993}. Even then, their flow velocity was chosen specifically to maintain $B^2=1$, and to be purely compressive $\vu=\nabla\phi$.}

We use a Gauss-Newton conjugate gradient method (described next), to go from a chosen divergence-free field $\vB$ towards a nearby spherically polarized solution. The amplitude of the converged state is characterized by 
\begin{align}
\avg{\delta B^2}&=\avg{\left|\vB-\avg{\vB}\right|^2}\nonumber\\&=1-\left|\avg{\vB}\right|^2.
\end{align}
We do not fix the mean field: it is free to change along with the fluctuation. We define
\begin{equation}
    A=\frac{\sqrt{\avg{\delta B^2}}}{\left|\avg{\vB}\right|}\label{eq:flucamp}
\end{equation}
as the normalized amplitude of the state.

\subsection{Gauss-Newton algorithm}
We use the Gauss-Newton method with the constraint (\ref{eq:constraint}). Linearizing around $\vB$, the Jacobian is
\begin{equation}
    \JJ\vd = \left(\nabla\cdot\vd, \TT(\vB\cdot\vd)\right),
\end{equation}
with $L^2$ adjoint (found by integration by parts, with boundary terms vanishing due to periodicity)
\begin{equation}
    \JJ^T (\lambda,\mu) = \TT_3(-\nabla\lambda + \mu\vB),
\end{equation}
with $\TT_3=(\TT,\TT,\TT)$ the 3-vector dealiasing operator. As mentioned above, the Gauss-Newton correction is not uniquely determined: we select it by 
\begin{equation}
    \vd = \arg\min\frac{1}{2}||\WW\vd||^2 \text{ subject to } \JJ\vd=-G(\vB),
\end{equation}
where the weighting is
\begin{equation}
    ||\WW\vd||^2 = \sum_{\vk}(1+k^2)^s|\vd(\vk)|^2.
\end{equation}
With $s=0$, this is the usual $L^2$ minimum-norm step, while with increasing $s$ the method is biased towards progressively smoother solutions. The Lagrangian of our constrained minimization is $\frac{1}{2}||\WW\vd||^2 - \langle (\lambda,\mu),\JJ\vd+G\rangle$, which is stationary when
\begin{equation}
    \vd = \WW^{-2}\JJ^T(\lambda,\mu), \quad \JJ \WW^{-2}\JJ^T (\lambda,\mu) = -G(\vB),\label{eq:step}
\end{equation}
with $\widetilde{\WW^{-2} f}= w(k^2)\tilde{f}$, and $w(k^2)=(1+k^2)^{-s}$. Since $G$ is quadratic, the remainder is exactly
\begin{equation}
    q(\vB+\vd) = q(\vB) +\vB\cdot\vd + \frac{1}{2}d^2, \quad \nabla\cdot(\vB+\vd) = \nabla\cdot{\vB}+\nabla\cdot{\vd}.
\end{equation}
By choosing the initial guess $\vB$ to already satisfy $\nabla\cdot\vB=0$, we can eliminate the Lagrange multiplier $\lambda$. Suppose we have such an initial $\vB$: then, the first row of $G(\vB)$ vanishes. The divergence row of Eq.~(\ref{eq:step}) then reads
\begin{equation}
    \nabla\cdot[\WW^{-2}\TT_3(-\nabla\lambda+\mu\vB)]=-\nabla\cdot\vB=0.
\end{equation}
Taking the Fourier transform, this reads
\begin{equation}
    w(k^2) \widetilde{\TT}\left[k^2\widetilde{\lambda} + i\vk\cdot\widetilde{(\mu\vB)}\right]=0.
\end{equation}
For $\vk\neq0$ and $w(k^2)\neq0$, this yields
\begin{equation}
    \widetilde{\lambda}(\vk) = -\frac{i\vk\cdot\widetilde{(\mu\vB)}}{k^2}, \quad \vk\neq 0.\label{eq:lambda}
\end{equation}
For $\vk=0$, the divergence row of Eq.~(\ref{eq:step}) is empty, and $\lambda$ is an arbitrary constant, so we can always determine $\lambda$ exactly. Substituting Eq.~(\ref{eq:lambda}) back into Eq.~(\ref{eq:step}), 
\begin{equation}
    \tilde{\vd}(\vk) = w(k^2)\widetilde{\TT}_3\left[\widetilde{(\mu\vB)} - \frac{\vk \vk\cdot\widetilde{(\mu\vB)}}{k^2}\right] = w(k^2) \widetilde{\TT}_3(\mathrm{I}-\hat{\vk}\hat{\vk})\widetilde{(\mu\vB)}.
\end{equation}
Transforming back into real space,
\begin{equation}
    \vd = \WW^{-2}\TT_3\PP(\mu\vB),\label{eq:findd}
\end{equation}
where $\PP$ is the solenoidal projection operator, and the remaining row of Eq.~(\ref{eq:step}) is
\begin{equation}
    \TT(\vB\cdot \WW^{-2}\TT_3\PP(\mu\vB)) = -\TT q(\vB).\label{eq:findmu}
\end{equation}
Note that the method does not preserve the mean field, as can be seen by setting $\vk=0$ in (\ref{eq:findd}). We reiterate that this method relies on the initial guess being divergence-free: to achieve this from an arbitrary initial condition, we first project the initial condition itself. Finally, note that, because $\WW^{-1}$, $\TT$ and $\PP$ commute and are self-adjoint, $\TT^2=\TT$, and $\PP^2=\PP$, the operator in (\ref{eq:findmu}) is self-adjoint and positive semi-definite, so we use the conjugate gradient method to iteratively solve for $\mu$. We precondition with $\mathsf{M}^{-1}=\TT(1+k^2)^{s}$, removing the $(1+k^2)^{-s}$ spread of the operator while leaving the spread due to the varying angle between $\vk$ and $\vB$. Each solve still takes a few hundred CG iterations.

After a step, set $\vB'=\vB+\vd$: with $\vd$ given by (\ref{eq:findd}), we have
\begin{equation}
    \TT q(\vB') = \frac{1}{2}\TT(d^2),
\end{equation}
which gives quadratic convergence for a sufficiently close initial guess $\vB$, provided $|\vd|\lesssim|\TT q|$. In practice, we reach machine precision in a small number of Gauss-Newton solves. The strict inequality in Eq.~(\ref{eq:dealias}) means that $\TT q$ is computed exactly on the grid.

\subsection{Classification of the state}\label{sec:class}
To assess the states produced by the algorithm, we perform resolution scans: take the state, interpolate to a finer grid by padding in Fourier space, reconverge, repeating this process several times and on each grid computing two metrics to answer two questions. First, is the band-limited state close to a continuum spherically-polarized state? We define a diagnostic
\begin{equation}
    \tailnorm = \max_{\vx}|q-\TT q|.
\end{equation}
We want this to be small, and to converge as the resolution increases. Second, is the continuum object our algorithm is approximating smooth? For this, we measure (similarly to \citealt{squire2022})
\begin{equation}
\maxgrad=\max_{\vx} |\nabla\vB|,
\end{equation}
as a function of resolution. Note that the overall energy spectrum tends to be blind to the sharp jumps this measurement can detect, because they are usually only present in a very small sub-volume.

We classify the states into two categories. In \emph{quasi-discontinuous} states, as we increase resolution, $\tailnorm$ stays near order unity, and $\maxgrad$ increases roughly linearly with the number of grid points in each direction $N$. Conversely, in \emph{smooth} states, $\tailnorm$ decreases rapidly with increasing resolution, and $\maxgrad$ becomes independent of resolution. It should be noted that all we can say about the quasi-discontinuous states with $\maxgrad\propto N$ is that this is true \emph{up to the limit of the available resolution:} there are states for which $\maxgrad\propto N$ at smaller $N$, but levels off at sufficiently large $N$.

\section{States reached from large-amplitude non-Alfv\'enic initial conditions usually develop large gradients}\label{sec:disc}
\begin{figure}
    \centering
    \includegraphics[width=\textwidth]{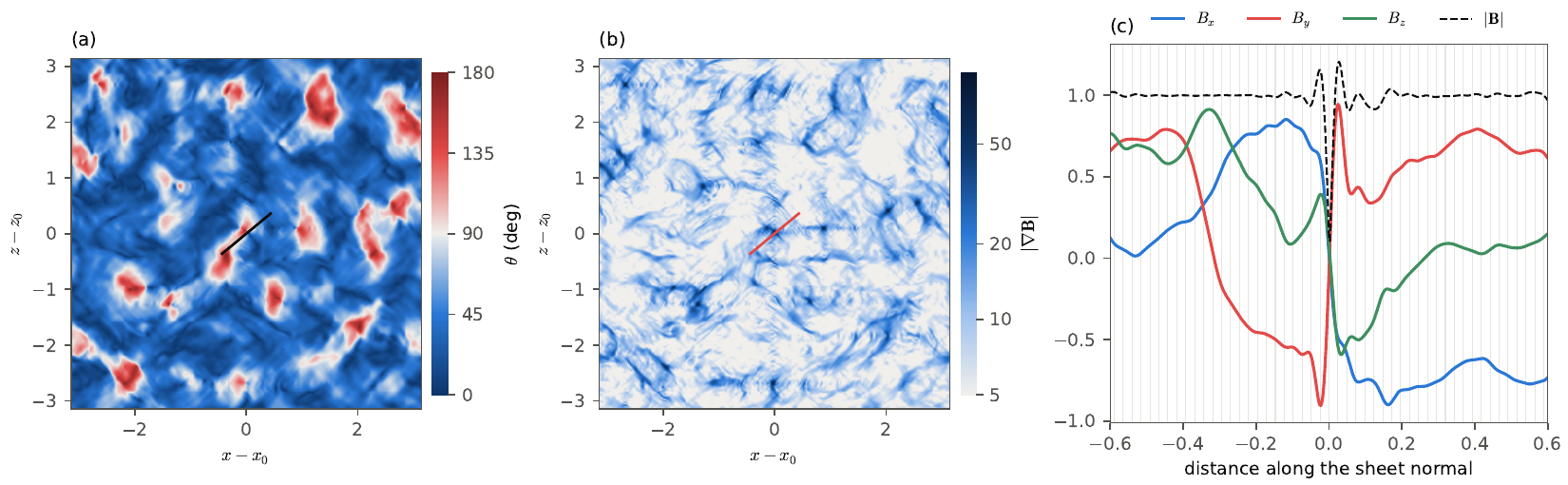}
    \caption{State reached from a random initial condition with $\delta B_{\mathrm{rms}}=1$ and an initial mean field $\avg{\vB}=0.8\hz$, at $N=256$; the planes plotted pass through the point $(x_0,y_0,z_0)$ of largest $|\nabla\vB|$. (a) Angle $\theta$ between $\vB$ and $\avg{\vB}$. (b) $|\nabla\vB|$, logarithmic scale, with all values below $|\nabla\vB|=5$ coloured the same. (c) Components of $\vB$ and $|\vB|$ along the line through that point in the direction of fastest variation of $\vB$ (marked in (a) and (b)), with the faint vertical lines showing the numerical grid.}
    \label{fig:largeamp_init_alg}
\end{figure}

\begin{figure}
    \centering
    \includegraphics[width=0.75\textwidth]{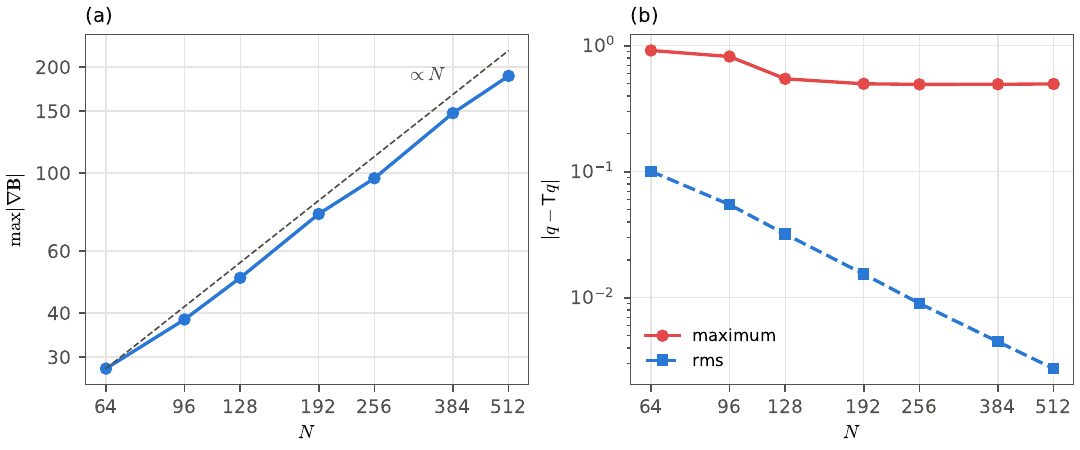}
    \caption{The state of Fig.~\ref{fig:largeamp_init_alg} converged at varying resolution. (a) $\maxgrad$; the dashed line is $\propto N$. (b) $|q-\TT q|$, assessed in terms of its maximum ($\tailnorm$) and rms over the grid.}
    \label{fig:largeamp_init_alg_diagnostics}
\end{figure}

As a first test of the algorithm, we initialize a field with a random divergence-free seed at wavenumbers $|\vk|\leq 8$ and an initial mean field $\avg{\vB}=0.8\hz$, with initial rms fluctuation amplitude $\delta B_{\mathrm{rms}}$. We then use the Gauss-Newton algorithm with $s=0$, which converges in a few sweeps (5--8) to our tolerance of $\max_{\vx}|\TT q|\leq10^{-13}$. With a large initial $\delta B_{\mathrm{rms}}$, the resulting state contains numerous sharp gradients, and by scanning in resolution from $64^3$ up to $512^3$, we find that $\maxgrad\propto N$, while $\tailnorm$ is order unity, settling at about $0.5$ for the highest resolutions. Fig.~\ref{fig:largeamp_init_alg} shows one example state with initial $\delta B_{\mathrm{rms}}=1$, plotting $\theta$ and $|\nabla\vB|$ in the $x$-$z$ plane containing the sharpest gradient, and a line cut through that gradient. The diagnostics $\maxgrad$ and $\tailnorm$ vs resolution $N$ for this state are shown in Fig.~\ref{fig:largeamp_init_alg_diagnostics}. It is worth noting that $\delta B_{\rm rms}$ in these figures corresponds to the initial states, not the converged spherically-polarized ones, which have normalized amplitude $A\approx 0.1$--$1.2$, increasing with $\delta B_{\rm rms}$.


\begin{figure}
    \centering
    \includegraphics[width=\textwidth]{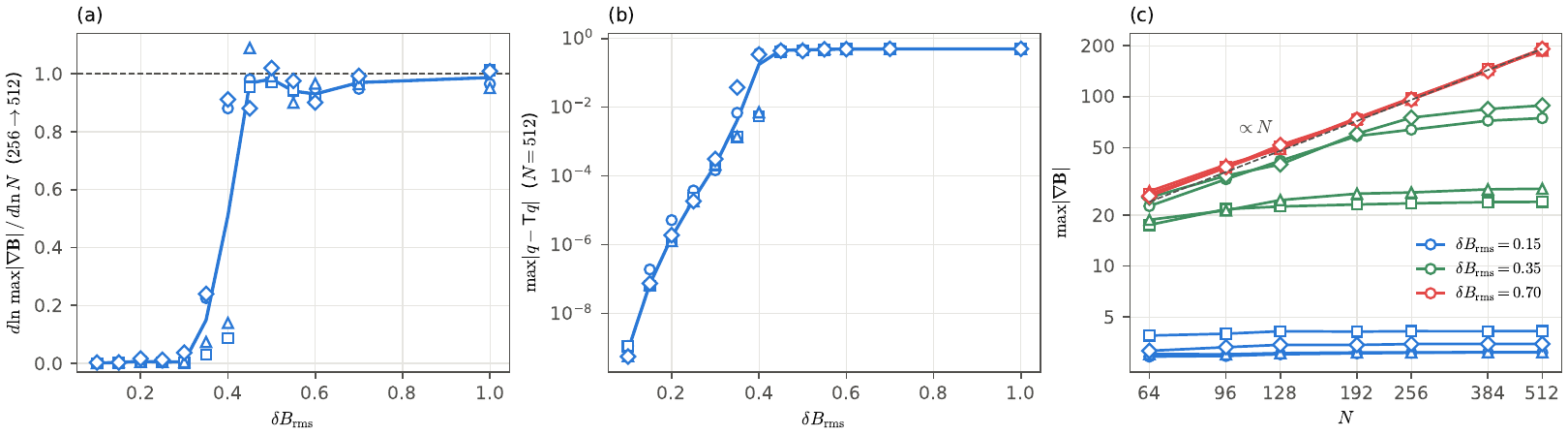}
    \caption{Random initial conditions as in Fig.~\ref{fig:largeamp_init_alg}, for four seeds (symbols) and thirteen values of the initial $\delta B_{\mathrm{rms}}$, each converged at $N=64$ and re-converged at $N=96$, $128$, $192$, $256$, $384$ and $512$; the line is the median over seeds. (a) Logarithmic slope of $\maxgrad$ between $N=256$ and $N=512$; the dashed line is $\maxgrad\propto N$. (b) $\tailnorm$ at $N=512$. (c) $\maxgrad$ against $N$ for the twelve cases with initial $\delta B_{\mathrm{rms}}=0.15$, $0.35$ and $0.70$; the dashed line is $\propto N$.}
    \label{fig:onset_disc_alg}
\end{figure}

We repeat this experiment for four different seeds, and thirteen different initial fluctuation amplitudes. As shown in Fig.~\ref{fig:onset_disc_alg}, there is a clear change of behaviour with amplitude: at small initial amplitude, $\maxgrad$ converges cleanly with $N$, and $\tailnorm$ is small, while at large initial amplitude, $\maxgrad\propto N$, and $\tailnorm\sim 1$\footnote{More precisely, since $q\geq- 1/2$, $\tailnorm\approx 0.5$ in these states: the band-limited field passes through nearly zero, i.e. contains a full reversal narrower than the grid spacing.}, suggesting that the true state contains steeper gradients than the maximum resolution here can resolve. Whether any are true discontinuities is unclear: for some seeds at intermediate amplitude, the curve of $\maxgrad$ versus $N$ initially appears linear, before levelling off once the true gradient is resolved at sufficiently high resolution (see Fig.~\ref{fig:onset_disc_alg}(c)). Finally, we note that using $s=1$ or $s=2$ in the algorithm does not make a significant difference to the outcome (not shown): ``cold starts'' from large-amplitude non-Alfv\'enic initial conditions seem to generically produce very large gradients. This suggests that at large amplitude, a random starting point is usually much closer to a steep state than a smooth one.

\section{Grown states: smooth solutions at very large amplitude}\label{sec:grow}
The results of the previous section suggest that care must be taken for our algorithm to find a smooth solution at large amplitude. It is, however, rather easy to find a smooth solution at small amplitude, which motivates the approach taken in this section. We start at small amplitude, and progressively grow to large amplitude, reconverging towards spherical polarization as we go. Our method consists of two nested procedures. The outer \emph{continuation step} generates progressively larger-amplitude spherically polarized solutions from an initial field. From a divergence-free field $\vB$, we add a small divergence-free ``seed'' of fixed shape $\boldsymbol{\Delta}$, parametrized by an amplitude $\delta \epsilon$, $\vB_{\rm new}=\vB+\delta \epsilon\boldsymbol{\Delta}$. In the runs reported here, we initially chose $\delta\epsilon=0.03$. We then use the inner Gauss-Newton method to converge from $\vB_{\rm{new}}$ towards a spherically polarized state, which we set as our new $\vB$, and repeat. If this new state is not spherically polarized to within some chosen tolerance ($\max_{\vx}|\TT q|\leq10^{-9}$ was chosen for this section), we halve $\delta\epsilon$ and redo the step: repeated halving is the signature of the algorithm being unable to find a nearby spherically-polarized state for the given grid and $\vB$. After two successful continuation steps, we increase $\delta\epsilon$ by a factor $1.3$ to speed up the growth to large amplitude, with a cap of $\delta\epsilon=0.08$. We label each state by $\epsilon=\sum_{\text{steps}}\delta\epsilon$: note that this is not the new amplitude of the state, just a label. Below, we refer to the grid that the states are grown on as the ``growth grid''. Once we reach some final amplitude, we then progressively increase the resolution, repeating the Gauss-Newton method to converge towards spherical polarization with a tolerance $\max_{\vx}|\TT q|\leq10^{-13}$ on the finer grid from the low-resolution state. We assess the degree to which $\maxgrad$ depends on $N$ or not, and the degree to which $\tailnorm$ decreases with $N$, to determine whether the state is smooth or quasi-discontinuous.

\begin{figure}
    \centering
    \includegraphics[width=0.75\textwidth]{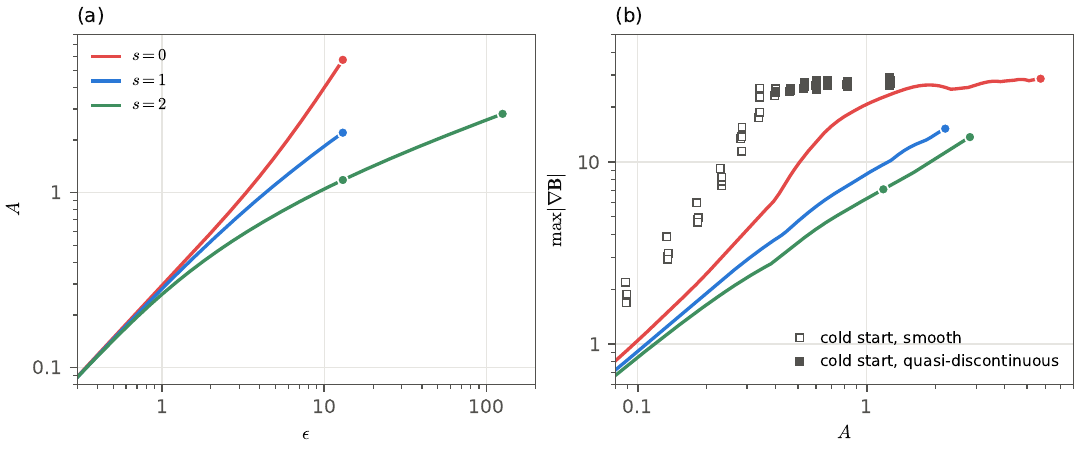}
    \caption{The same seed grown with $s=0$, $1$ and $2$. (a) Fluctuation amplitude $A$ (Eq.~\ref{eq:flucamp}) against the label $\epsilon$. (b) $\maxgrad$ against $A$, measured on the growth grid, $N=64$. Filled circles mark the four states that are re-converged at higher resolution. Squares are the 52 states of Fig.~\ref{fig:onset_disc_alg}, also at $N=64$: open where $\maxgrad$ is independent of $N$, filled where $\maxgrad\propto N$, both assessed at $N=512$. Since these start from a seed with $|\vk|\leq8$ instead of $|\vk|\leq4$, their gradients are larger at the same $A$. Note that $\maxgrad\approx30$ is the largest gradient the $N=64$ grid can represent.}
    \label{fig:grow_path}
\end{figure}

To a uniform field along $\hz$, we add a divergence-free seed $\boldsymbol{\Delta}$ with fixed random amplitudes in $|\vk|\leq 4$ on a $64^3$ grid. We perform our growth procedure with this (hereafter fixed) initial seed for $s=0,1,2$; in these runs, no step failed and so $\delta\epsilon$ quickly reached the cap of $\delta\epsilon=0.08$. In Fig.~\ref{fig:grow_path}(a), it can be seen that at the same $\epsilon$, each has a different fluctuation amplitude $A$.

The amplitude grows more slowly with higher $s$: this is because a larger fraction of the additional amplitude $\delta \epsilon$ added on each iteration is removed during the Gauss-Newton step. It is perhaps fairer to compare the states at matched $A$ (Eq.~\ref{eq:flucamp}), so we plot $\maxgrad$ as a function of $A$ in Fig.~\ref{fig:grow_path}(b). As expected, choosing higher $s$ biases the path towards lower gradients at matched amplitude. Moreover, starting from large amplitude (the survey in Sec.~\ref{sec:disc}, plotted as squares on Fig.~\ref{fig:grow_path}(b)) causes the solutions to become quasi-discontinuous at much lower amplitude than the growth method described in this section with $s=1,2$.

Results from continuation up to $\epsilon=13.01$ are shown in the first three columns of Table~\ref{tab:grow}. At the final $\epsilon=13.01$, the $s=0$ state is quasi-discontinuous, with $\maxgrad\propto N$ and $\tailnorm\sim1$, while the $s=1,2$ states are fully converged and smooth. 

\begin{figure}
    \centering
    \includegraphics[width=0.75\textwidth]{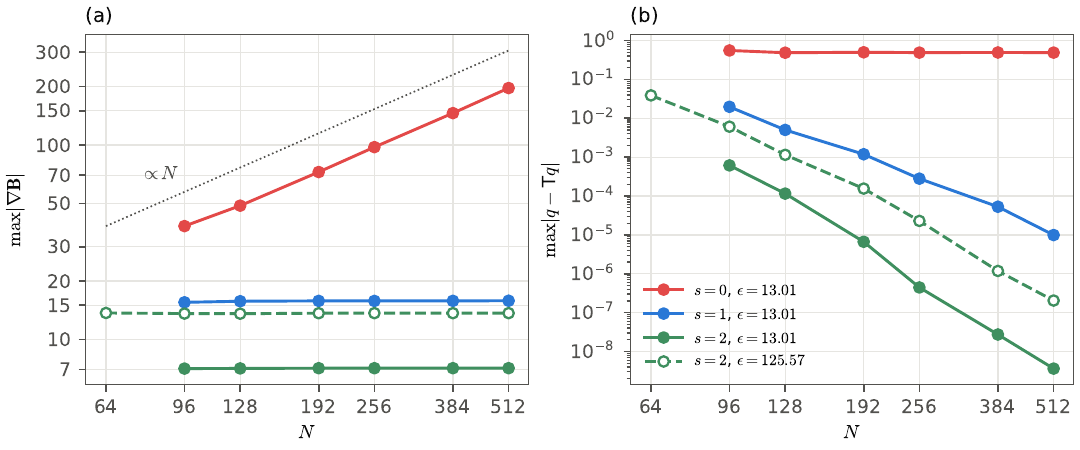}
    \caption{The four states of Table~\ref{tab:grow} re-converged at increasing resolution. (a) $\maxgrad$; the dotted line is $\propto N$. (b) $\tailnorm$. Colours give $s$ as in Fig.~\ref{fig:grow_path}; the dashed line with open circles is the $s=2$ state at $\epsilon=125.57$.}
    \label{fig:grow_ladder}
\end{figure}

For the $s=2$ state, we also continue growing until $\epsilon=125.57$, shown in the final column: at this final point, we attain nearly complete reversal of the field (largest $\theta=179.8^\circ$), with 24\% of the volume reversing relative to the mean field ($\theta>90^\circ$), and $\maxgrad =13.7$ independent of $N$ (see Fig.~\ref{fig:grow_ladder}). Meanwhile, $\tailnorm$ decreases rapidly with $N$. This state can therefore be considered a fully-converged, smooth, three-dimensional spherically polarized state. 

\begin{figure}
    \centering
    \includegraphics[width=0.85\textwidth]{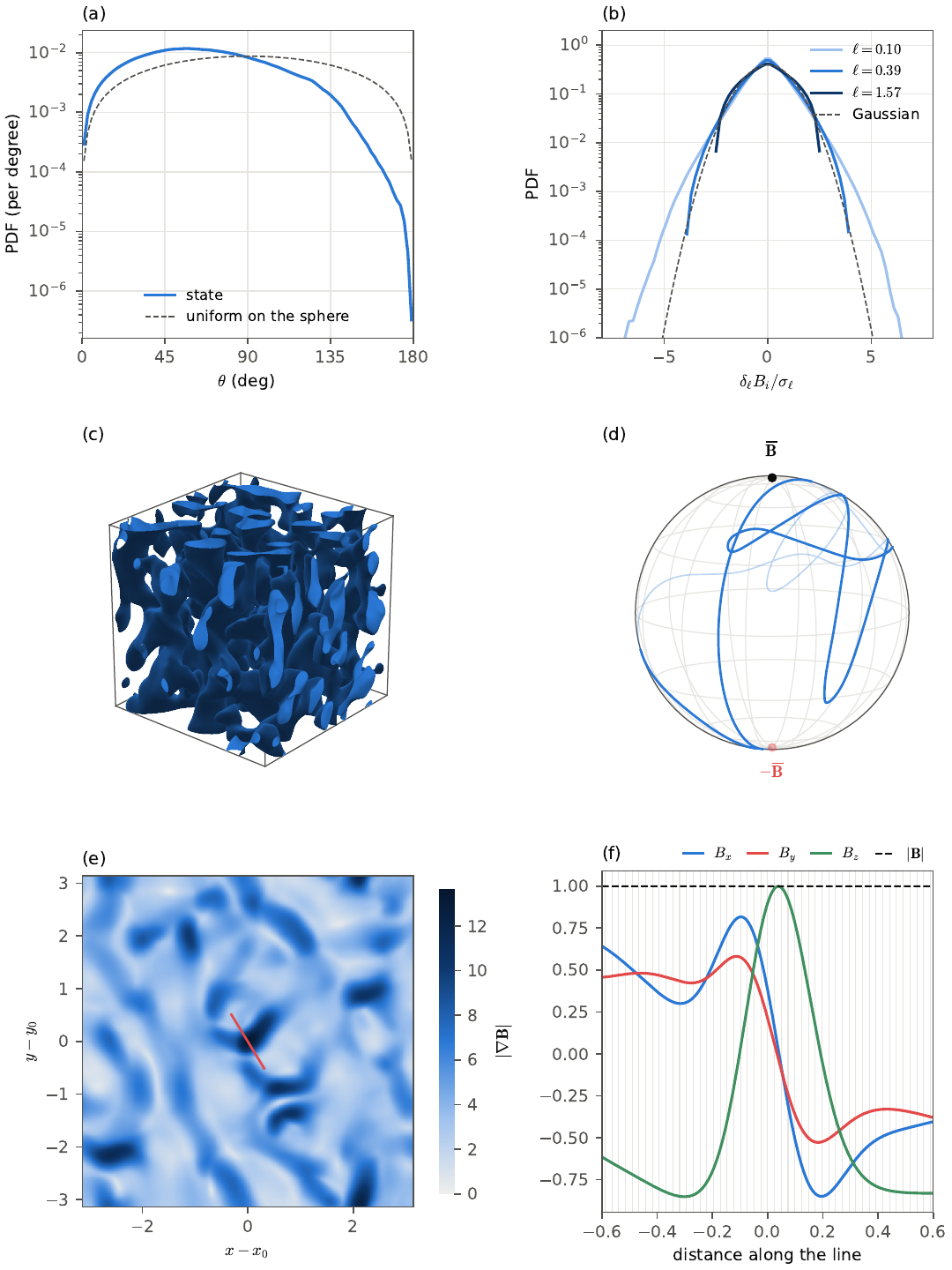}
    \caption{The $s=2$ state at $\epsilon=125.57$ ($A=2.8$), at $N=256$. (a) PDF over the volume of the angle $\theta$ between $\vB$ and $\avg{\vB}$; the dashed line is a direction distributed uniformly on the sphere. (b) PDFs of the increments $\delta_\ell B_i=B_i(\vx+\ell\hat{\ve}_j)-B_i(\vx)$ at three separations $\ell$, over all positions, components $i$ and directions $j$, each divided by its rms $\sigma_\ell$; the dashed line is a Gaussian. (c) The surfaces $\vB\cdot\avg{\vB}=0$ ($\theta=90^\circ$) in the periodic box of side $2\pi$. (d) Direction of $\vB$ on the unit sphere along the line in $x$ through the point of largest $\theta$; $\avg{\vB}$ points to the top, and the part of the curve on the far side is drawn faint. (e) $|\nabla\vB|$ in the $x$--$y$ plane through the point $(x_0,y_0,z_0)$ of largest $|\nabla\vB|$. (f) Components of $\vB$ and $|\vB|$ along the line through that point in the direction of fastest variation of $\vB$ (marked in (e)), over the same length as in Fig.~\ref{fig:largeamp_init_alg}(c); faint vertical lines show the grid spacing.}
    \label{fig:grow_state}
\end{figure}

Figure~\ref{fig:grow_state} illustrates this final state. The probability density function of $\theta$ in (a) shows that nearly the whole sphere is covered by the state. In (b), we plot the distribution of fluctuation increments normalized to their rms value at three different separations $\ell$. Similar to turbulence \citep{mallet3d}, the probability distributions are distinctly non-Gaussian, with heavy tails at small separation $\ell$. The generation of this intermittency is not at all by the same mechanism as in fully-developed turbulence, and it would be interesting to assess the relative importance of these two sources of intermittency in the imbalanced solar wind turbulence \citep{bowen2025b}. (c) shows the $\theta=90^\circ$ surface: the state is clearly non-trivially three-dimensional. (d) shows the path taken by the field vector along a line drawn across the box containing the point of largest $\theta$. Finally, (e--f) show the gradients in the $x$--$y$ plane and along a line containing the maximum gradient, similarly to Figure~\ref{fig:largeamp_init_alg}: unlike that earlier figure, the state remains very smooth. This end state is available at \url{https://doi.org/10.5281/zenodo.24731950}, along with supplementary movies showing how the state evolves as it is grown from small amplitude.

\begin{table}
    \centering
    \begin{tabular}{lcccc}
    \hline
    $s$ & 0 & 1 & 2 & 2 \\
    $\epsilon$ & 13.01 & 13.01 & 13.01 & 125.57 \\
    \hline
    $|\avg{\vB}|$ & 0.175 & 0.417 & 0.647 & 0.340 \\
    $A$ & 5.62 & 2.18 & 1.18 & 2.77 \\
    Largest $\theta$ & $180.0^\circ$ & $177.4^\circ$ & $133.0^\circ$ & $179.8^\circ$ \\
    Volume with $\theta>90^\circ$ & 38\% & 18\% & 3.0\% & 24\% \\
    \hline
    $\maxgrad$, $N=64$ & 28.6 & 15.2 & 7.07 & 13.7 \\
    $\maxgrad$, $N=512$ & 196 & 15.8 & 7.12 & 13.7 \\
    Slope $384\to512$ & 1.03 & 0.004 & 0.001 & 0.001 \\
    $\tailnorm$, $N=512$ & 0.49 & $9.9\times10^{-6}$ & $3.6\times10^{-9}$ & $2.0\times10^{-7}$ \\
    \hline
    \end{tabular}
    \caption{The four grown states marked in Fig.~\ref{fig:grow_path}, all from the same seed and grown at $N=64$, re-converged up to $N=512$ (Fig.~\ref{fig:grow_ladder}). $A$ is defined in Eq.~\ref{eq:flucamp}, and $\theta$ is the angle between $\vB$ and $\avg{\vB}$; these, and the largest $\theta$ over the grid points, are at $N=512$. The slope is $\dd\ln\maxgrad/\dd\ln N$ between the last two resolutions.}
    \label{tab:grow}
\end{table}

\section{Discussion}
Despite the more than five decades since the discovery of spherically polarized Alfv\'en waves \citep{belcher1971,goldstein1974}, quite a lot is yet to be understood about their three-dimensional structure, with various schemes for numerically generating them \citep{roberts2012,valentini2019,squire2022,huang2026,tenerani2026} suggesting that discontinuities often seem to form. In this paper, we study spherical polarization with a combination of analytic theory and numerics. We attempt to answer two long-standing questions.
\setcounter{question}{0}
\begin{question}
    Do smooth, truly three-dimensional spherically polarized configurations of $\vB$ exist at any amplitude $\delta B/B\leq2$?
    \answerline{Yes, they do: we find closed-form solutions in Sec.~\ref{sec:3d_helix_family} (and in Appendix~\ref{app:octant}), and are able to numerically generate smooth states at very large amplitude in Sec.~\ref{sec:grow}.}
\end{question}
\begin{question}
    In what situations and why do discontinuities form in spherically polarized states?
    \answerline{Unless we carefully guide our numerical algorithm (Sec.~\ref{sec:alg}) towards a smooth state, by both penalizing gradients in our optimization and growing the state slowly from small to large amplitude, we find that it usually generates very sharp gradients (Secs.~\ref{sec:disc}--\ref{sec:grow}). This suggests that while smooth states exist at every amplitude (see Q\ref{q:smooth}), an arbitrarily chosen starting point is typically much closer to a sharp state than a smooth one.
    }
\end{question}
As part of this, we have explained in Sec.~\ref{sec:bg} why many previous schemes for generating 3D spherically polarized states \citep{roberts2012,valentini2019,tenerani2026} produce discontinuities: by prescribing part of the state (e.g. one particular component), these schemes have restricted themselves to a subset of states which are usually not smooth. Our closed-form family of smooth solutions in Sec.~\ref{sec:3d_helix_family} is designed specifically as a prescription scheme that avoids this problem. We also show in Appendix~\ref{app:twist} that to avoid discontinuities, a non-trivial spherically polarized state must necessarily have a nonzero ``twist'', or field-aligned current, $\sigma=\vB\cdot\nabla\times\vB$, somewhere in space. This is in natural agreement with the intuitive picture of Alfv\'en waves as twists of the field along its own direction.

The suggestion that an arbitrary starting point is generally more likely to be close to a sharp spherically polarized state than a smooth one may be the reason why observed switchback boundaries in the Parker Solar Probe observations are often rather sharp \citep{bale2019,kasper2019,krasnoselskikh2020}. One parsimonious theory of switchback generation is that they are formed from initially small or moderate-amplitude Alfv\'en waves, whose normalized amplitude $\delta B/B$ grows as they propagate away from the Sun while maintaining their spherical polarization \citep{squire2020,shoda2021,mallet2021,bowen2025b}. Nothing about the (MHD-scale) expansion dynamics involved is known to select smooth states, so, by analogy with our numerical algorithm (with $s=0$, so that gradients are not penalized), sharp gradients will likely often form. This is rather different from earlier suggestions that true discontinuities are unavoidable \citep{tenerani2026}: quasi-discontinuities are not geometrically necessary, but depend on the particular path taken. We do not yet know if our numerical states are forming true discontinuities, or just gradients sharper than our grid can hold. 

Further theoretical work is needed to quantify precisely where and why sharp gradients form. Perhaps a fruitful line of inquiry will be to extend our result in Appendix~\ref{app:twist}, that smooth, nontrivial Alfv\'en waves require that the twist $\sigma\neq0$ somewhere in space. Moreover, our numerical procedure in Sec.~\ref{sec:alg} can be used to generate large-amplitude, three-dimensional, spherically polarized initial conditions for MHD simulations, both to study the effect of dynamical expansion (e.g. using the expanding box model, \citealt{grappin1993}) and for studies of how switchbacks can be eroded by MHD processes like the parametric decay instability \citep{tenerani2020,marriott2026}. 

Our results suggest that some of the non-Gaussianity in the observed heavy-tailed distributions of fluctuation increments in the solar wind may be unrelated to turbulence, forming naturally from spherically-polarized states at large amplitude (see Fig.~\ref{fig:grow_state}(b)). A detailed survey of switchback boundaries and interiors would likewise be extremely useful, to determine how quasi-discontinuous they actually are, and whether the near-discontinuities are linked to extended regions with small field-aligned current $\sigma$ (see Appendix~\ref{app:twist}). This final suggestion is well suited to multi-spacecraft missions like HelioSwarm \citep{klein2023}.

\textbf{Declaration of Interests.--} The author reports no conflict of interest.

\textbf{Data Availability.--} The scripts required to reproduce all of the figures in this paper are at \url{https://github.com/alfredmallet/jax_constantB}. Additionally, the datacube for the large-amplitude $s=2$ state depicted in Fig.~\ref{fig:grow_state} is available at \url{https://doi.org/10.5281/zenodo.24731950}.

\textbf{Acknowledgements.--} 
This work was supported by NASA HSR grant 80NSSC24K0272, NSF SHINE grant \#2601322, and NASA contract NNN06AA01C. Generative AI, specifically Claude Fable and GPT-6 Astra, were used to assist with algebra, coding, proofreading and data analysis.

\appendix

\section{A simple, moderate-amplitude closed-form state}\label{app:octant}
Here we present another, rather simple, three-dimensional closed-form family of spherically polarized solutions, with no ignorable coordinate. In Cartesian coordinates $x,y,z$, the magnetic field is given by
\begin{equation}
    \vB = \left(\sqrt{1-M(z)-N(y)}, \sqrt{G(x)+M(z)},\sqrt{N(y)-G(x)}\right).
\end{equation}
The functions $M,N,G$ must satisfy
\begin{equation}
    M(z)+N(y)\leq 1, \quad G(x)+M(z)\geq 0, \quad N(y)-G(x)\geq0.
\end{equation}
Since each component is independent of its own spatial coordinate, $\nabla\cdot\vB=0$ by construction; moreover, clearly $B^2=1$: the state is spherically polarized. Due to the restrictions on the functions $M,N,G$, this family is limited in amplitude, with $\vB$ confined to a single octant of the sphere.

Various functions can be chosen; for example, assuming periodicity in all three coordinates, we can choose
\begin{equation}
    G=g + a\sin x, \quad M = m + b \sin z, \quad N = n+c\sin y,
\end{equation}
and find that $a+b+c\leq 1/2$. Choosing to spread the variation equally, $a=b=c\leq1/6$, $g+m=1/3$ and $m+n=2/3$. We can choose $g=0$, hence $m=n=1/3$. The mean-square magnetic field in each direction is $\avg{B_i^2}=1/3$, and by symmetry the mean field $\avg{\vB}\propto (1,1,1)$. Note that while in this concrete example $M,N,G$ are all monochromatic, each component of $\vB$ has infinite Fourier support: one degenerate aspect of this whole family is that the Fourier transform is only non-zero on the coordinate planes $k_i=0$ with $i = x,y,z$.

This is in some sense a fully three-dimensional analogue of the \citet{barnes1974} one-dimensional example in Sec.~\ref{sec:barnes}: at the amplitude limit, $a=b=c=1/6$, there are isolated points at which components touch zero, and the gradient of the magnetic field is discontinuous. For any smaller amplitude $a=b=c < 1/6$, the fluctuations are not only smooth, but analytic.


\section{Twisted magnetic field lines and the role of field-aligned current}\label{app:twist}
We define
\begin{equation}
    \sigma = \vB \cdot \nabla\times\vB,
\end{equation}
which is proportional to the field-aligned current density, and measures the ``twisting'' of magnetic field along itself. It will turn out that this twisting is \emph{necessary} to form smooth, non-trivial spherically polarized solutions. It is instructive to look at this in stages: one-, two-, and finally three-dimensional solutions.
\subsection{One dimension}
Let us assume that $\vB$ varies in the $\hat{\vx}$ direction. $\nabla\cdot\vB=0$ implies $B_x$ is constant. $B^2=1$ means we may write
\begin{equation}
    \vB = (B_x, B_\perp\cos\theta(x), B_\perp\sin\theta(x)),
\end{equation}
with $B_x^2 + B_\perp^2 =1$. Now,
\begin{equation}
    \sigma = \vB\cdot \nabla\times\vB = -B_\perp^2\frac{d\theta}{dx},
\end{equation}
and so $\sigma=0$ implies either $B_\perp^2=0$ or $\theta$ constant: both of which lead to constant $\vB$.
\subsection{Two dimensions and Barnes' theorem}
\citet{barnes1976} proved, contrary to a supposition in \citet{goldstein1974}, that no smooth nonlinear Alfv\'en wave solution is possible with ``plane-polarized'' $\vB$ confined to a plane. Specifically, it was proved that for a divergenceless vector field $\vB$, with $B^2$ constant and $\vB\cdot\hz=B_z$ zero everywhere for some unit vector $\hz$, then $\vB$ is constant in all planes perpendicular to $\hz$, i.e. $\vB=\vB(z)$. 

We prove a related statement involving $\sigma$ in the two-dimensional case. First, we note that a two-dimensional field $\vB$, with, for example, $B_z=0$ and $\partial \vB/\partial z=0$, is automatically twist-free ($\sigma=0$), since $\nabla\times\vB \parallel \hz$.
\begin{theorem}
    Let $\vB$ be a smooth divergenceless unit vector field, with
\begin{equation}
    B_z=0, \quad \partial \vB/\partial z=0,\label{eq:2dB}
\end{equation} 
i.e., two-dimensional, $\vB:\mathbb{R}^2\to\mathbb{S}^1$. Then, the field $\vB$ is constant.
\end{theorem}
\begin{proof}
    $\vB$ is a solenoidal two-dimensional field, and so may be written $\vB=\hz\times\nabla\Psi$, where $\Psi$ is the magnetic flux function. The condition $B^2=1$ may be written as
    \begin{equation}
        \left|\nabla\Psi\right|=1,
    \end{equation}
    the eikonal equation. Defining $\vv=\nabla\Psi$, a field perpendicular to $\vB$ at every point, and $\vr(s)$ an integral curve of $\vv$, where $s$ is the path length,
    \begin{equation}
        \frac{d\vr}{ds} = \nabla\Psi(\vr(s)).
    \end{equation}
    Now, the curvature of $\vr$ is 
    \begin{equation}
        \frac{d^2\vr}{d s^2} = \frac{d}{ds}\nabla\Psi = \frac{d\vr}{ds}\cdot\nabla\nabla\Psi = \nabla\Psi\cdot\nabla\nabla\Psi = \frac{1}{2}\nabla(|\nabla\Psi|^2)=0,
    \end{equation}
    so the integral curves are complete straight lines, traversed at unit speed. The field $\vv$ is smooth, and integral curves of a smooth field are unique and do not cross. Non-parallel straight lines in $\mathbb{R}^2$ always cross, so all the integral curves are parallel. Hence, $\vv$ is a single constant vector, and so also is $\vB=\hz\times\vv$.
\end{proof}
Thus, in a two-dimensional world, nonlinear Alfv\'en waves would be forced to contain discontinuities (caustics): since $B^2$ is constant across these discontinuities, they are rotational. Allowing $B_z\neq0$ (while still keeping $\partial\vB/\partial z=0$) breaks this conclusion: $\sigma\neq 0$, and smooth solutions can exist \citep{landi2005,tenerani2020,shi2024}.
\subsection{Three dimensions}
In three dimensions, $\sigma\neq0$ is allowed, a significant freedom compared to the strictly 2D case. We will prove a generalization of the 2D theorem, reinforcing the fact that $\sigma$ is the quantity that allows non-trivial smooth structure. 
\begin{lemma}
    If $\sigma=0$ for a differentiable unit vector field $\vB$ on $\mathbb{R}^3$, then integral surfaces everywhere perpendicular to $\vB$ exist, and foliate $\mathbb{R}^3$.\label{lem:frob}
\end{lemma}
\begin{proof}
    For any two vector fields $\vu,\vv$ both perpendicular to $\vB$, the component of the Lie bracket of $\vu$ and $\vv$ along $\vB$ vanishes if $\sigma=0$,
    \begin{align}
        \left[\vu,\vv\right]\cdot\vB &= \vB\cdot(\vu\cdot\nabla\vv - \vv\cdot\nabla\vu),\nonumber\\
        &= \vu \cdot (\vv\cdot\nabla) \vB-\vv \cdot (\vu\cdot\nabla) \vB \nonumber\\
        &=u_i v_j (\partial_j B_i - \partial_i B_j) \nonumber\\
        &= -(\vu\times\vv)\cdot (\nabla\times\vB) \nonumber \\
        &= -\sigma(\vu\times\vv)\cdot\vB,
    \end{align}
    where from the first to second lines we used $\vu\cdot\vB=\vv\cdot\vB=0$, and the final line follows since $\vu\times\vv \parallel \vB$. Therefore, when $\sigma=0$, the plane field perpendicular to $\vB$ is involutive, and by the global Frobenius theorem \citep{lee2012}, the plane field is integrable, and its maximal integral surfaces foliate $\mathbb{R}^3$.
\end{proof}
The crux of our argument will be that these foliating integral surfaces turn out to be parallel planes, and so $\vB$ is constant: to prove this, using a result derived independently by three groups \citep{docarmo1979,fischercolbrie1980,pogorelov1981}, we need to first show that the surfaces are minimal, stable, and complete.
\begin{lemma}
    If, additionally, the unit vector field $\vB$ of Lemma~\ref{lem:frob} is divergenceless, then the surfaces are area-minimizing, and hence minimal and stable.\label{lem:area}
\end{lemma}
\begin{proof}
    Define the flux through a patch of a surface $S$ with closed boundary $C$ as 
    \begin{equation}
        \Phi = \int_S \vB\cdot\hn \dd A.
    \end{equation}
    Because $|\vB\cdot\hn|\leq B=1$, $\Phi \leq A$, the area of $S$, with equality when $\hn=\vB$.
    
    The foliating integral surfaces are two-sided, with a well defined normal $\hn=\vB$, and so all patches of these surfaces $S$ satisfy $\Phi(S) = A(S)$. For any competitor surface $S'$ with the same boundary $C$, the flux $\Phi(S')=A(S)$, because $\nabla\cdot\vB=0$, and $\Phi(S')\leq A(S')$ by the bound above, whence $A(S')\geq A(S)$: every compact patch of foliating integral surface has least area for its boundary. Such an area-minimizing surface is a critical point of the area under compact perturbations (minimal), with additionally nonnegative second variation of the area (stable).\footnote{There is a whole zoo of minimal surfaces that are not stable; for example, the complete catenoid.}
\end{proof}
Because our surfaces are maximal foliating surfaces of $\mathbb{R}^3$, they are automatically complete, an apparently standard fact in foliation theory: we include a short proof for completeness.
\begin{lemma}
    Let $L$ be a maximal foliating surface of a complete manifold $M$. Then, $L$ is complete. \label{lem:complete}
\end{lemma}
\begin{proof}
    Suppose that there is a finite-length curve $\gamma:[0,T)\to L$ with endpoint not in $L$. $\gamma(t)$ is also a curve of finite length contained in $M$, stopping at the point $p$ in $M$ by the completeness of $M$. Now, around $p$ take coordinates $u,v,w$, with  $\partial/\partial u,\partial/\partial v$ tangent to the foliating plane field, and the integral surfaces the slices of constant $w$. The tail of $\gamma$ is everywhere tangent to the plane field, so $w$ must be constant along it. Taking the limit as $t\to T$, the constant is $w(p)$, and $\gamma(t)\to p$ within the slice through $p$. This slice is a connected integral surface meeting $L$, since it contains the tail of $\gamma$, and so it is contained in $L$ because $L$ is maximal. Thus, $p$ is in $L$, contradicting the choice of $\gamma$. So, every finite-length curve in $L$ has endpoint also in $L$, meaning that $L$ is complete.
\end{proof}
Finally, we are in a position to prove the main theorem.\footnote{While it may seem obvious that our area-minimizing foliating surfaces are flat, in fact, in dimension $n\geq8$, minimizing foliating hypersurfaces need not be flat hyperplanes \citep{bombieri1969,solomon1986}, hence our invocation of \citet{docarmo1979} for $\mathbb{R}^3$.}
\begin{theorem}
    Let $\vB$ be a twice-differentiable, divergenceless unit three-vector field on $\mathbb{R}^3$, with $\sigma=\vB\cdot\nabla\times\vB=0.$ Then, $\vB$ is constant.
\end{theorem}
\begin{proof}
    By Lemma~\ref{lem:frob}, maximal foliating surfaces exist everywhere perpendicular to $\vB$. By Lemma~\ref{lem:area}, they are area-minimizing, and so are minimal and stable; they are two-sided since the vector $\vB$ defines a unique normal direction. By Lemma~\ref{lem:complete}, the surfaces are complete. Then, by a theorem due to \citet{docarmo1979,fischercolbrie1980,pogorelov1981}, the foliating surfaces are flat planes with a fixed normal $\vB$. Foliating surfaces are disjoint, while non-parallel planes in $\mathbb{R}^3$ always intersect; therefore, all the surfaces are parallel; and continuity of $\vB$ means that the direction of $\vB$ is fixed from surface to surface. Then, $\vB$ is constant in $\mathbb{R}^3$.
\end{proof}
What was the point of all this? We have shown that states with $\sigma=0$ globally must be either trivial or discontinuous (see the next subsection). These results place the proof in \citet{barnes1976} that no plane-polarized Alfv\'en wave exists on a more general basis: 2D spatial variation with 2D magnetic field configurations necessarily have $\sigma=0$. We have shown that it is $\sigma$ that allows the freedom for the known smooth 2D (two-dimensional gradients but a component of $\vB$ out of the plane) and the smooth three-dimensional solutions developed in Secs.~\ref{sec:3d_helix_family} and \ref{sec:grow} to be possible. Moreover, $\sigma$ is proportional to the field-aligned current, and is measurable \emph{in situ}, especially with new multi-spacecraft observations afforded by the upcoming HelioSwarm mission \citep{klein2023}: smooth spherically polarized fluctuations must carry field-aligned current somewhere. Constant-$B^2$ configurations with $\sigma=0$ over an extended region should, at least deep inside their boundaries\footnote{The theorem is strictly global, but it may be possible to bound the curvature within any finite $\sigma=0$ region.}, be either roughly uniform or contain discontinuities (caustics and/or rotational discontinuities).

\subsection{A family of 3D singular Alfv\'en wave states with zero twist}
It is possible to construct a family of singular solutions with zero twist. Let $\vB(s)$ be a smooth curve of unit vectors, and $c(s)$ be a smooth scalar function; we define $s(\vx)$ implicitly by membership of the plane given by
\begin{equation}
    \vB(s)\cdot \vx = c(s).\label{eq:plane}
\end{equation}
The field is $\vB(\vx)=\vB(s(\vx))$. Differentiating with respect to $s$, define $D=\vB'\cdot \vx - c'$; note $s(\vx)$ only exists where $D\neq0$. Taking the gradient of (\ref{eq:plane}), $\nabla s = -\vB/D$. Then, $\partial_i B_j = - B_j'B_i/D$. Since $\vB$ is a unit vector, $\vB\cdot\vB'=0$, and so $\nabla\cdot\vB=0$. Also, $\nabla\times\vB = -\vB\times\vB'/D$, so $\sigma=\vB\cdot(\nabla\times\vB)=0$. 

On surfaces where $D=0$, neighbouring planes collide and form caustics. Where multiple alternative branches of solutions to Eq.~(\ref{eq:plane}) exist in the same region, caustics can be avoided by gluing two branches together, introducing rotational discontinuities into the system (provided that this is done over an interface tangent to the jump in $\vB$, to maintain $\nabla\cdot\vB=0$). If the caustic bounds a region with no branch at all, this replacement by discontinuities is not possible. Note also that this family's $\vB$ can wander anywhere on the sphere, and that for generic $\vB$ and $c$ the state is genuinely three-dimensional, with no continuous symmetry.

\bibliographystyle{jpp}
\bibliography{mainbib}
\end{document}